\documentclass[10.5pt,compsoc]{tst}
\usepackage{graphicx}
\usepackage{footmisc}
\usepackage{subfigure}
\usepackage{url}
\usepackage{multirow}
\usepackage[noadjust]{cite}
\usepackage{amsmath,amsthm}
\usepackage{amssymb,amsfonts}
\usepackage{booktabs}
\usepackage{color}
\usepackage{ccaption}
\usepackage{booktabs}
\usepackage{float}
\usepackage{fancyhdr}
\usepackage{caption}
\usepackage{xcolor,stfloats}
\usepackage{comment}
\graphicspath{{figures/}}
\usepackage{cuted}  
\usepackage{captionhack}
\usepackage{epstopdf}
\usepackage{amsmath}
\usepackage{amssymb}
\usepackage{amsthm,amsmath,amssymb}
\usepackage{mathrsfs}
\usepackage{algorithm}  
\usepackage{algpseudocode}   
\usepackage{graphicx}
\graphicspath{{figures/}}

\usepackage{multirow}
\usepackage{color}
\usepackage{graphicx}
\usepackage{float}
\usepackage{subfig}
\usepackage{algorithmicx}
\usepackage{algorithm}
\usepackage{algpseudocode}

\usepackage{array}
\usepackage{bm}

\usepackage{makecell}
\usepackage{tabularx}
\usepackage{changepage}

\headevenname{\normalsize{\textbf{\emph{Tsinghua Science and Technology, xxxxx}} 20xx, 2x(x): xxx--xxx}}%
\headoddname{{\sf 
Xiaoling Han et al.:
}\quad {\textbf{\emph{Design of a Maritime Autoencoder Communication System Based on Attention Mechanisms and DenseBlock}}}}%

\newtheoremstyle{mystyle}{0pt}{0pt}{\normalfont}{1em}{\bf}{}{1em}{}
\theoremstyle{mystyle}
\renewcommand\figurename{Fig.~}

\newcommand{\nop}[1]{}

\makeatletter
\renewcommand{\@biblabel}[1]{[#1]\hfill}
\makeatother

\begin{document}

\thispagestyle{empty}

\clearpage

\hyphenpenalty=50000

\makeatletter
\newcommand\mysmall{\@setfontsize\mysmall{7}{9.5}}

\newenvironment{tablehere}
  {\def\@captype{table}}
  {}
\newenvironment{figurehere}
  {\def\@captype{figure}}
  {}

\thispagestyle{plain}%
\thispagestyle{empty}%

\let\temp\footnote
\renewcommand \footnote[1]{\temp{\normalsize #1}}
{}
\vspace*{-40pt}
\noindent{\normalsize\textbf{\scalebox{0.885}[1.0]{\makebox[5.9cm][s]
{TSINGHUA\, SCIENCE\, AND\, TECHNOLOGY}}}}

\vskip .2mm
{\normalsize
\textbf{
\hspace{-5mm}
\scalebox{1}[1.0]{\makebox[5.6cm][s]{%
I\hfill S\hfill S\hfill N\hfill{\color{white}%
l\hfill l\hfill}1\hfill0\hfill0\hfill7\hfill-\hfill0\hfill2\hfill1\hfill4
\hfill \color{white}{\quad 0\hfill ?\hfill /\hfill ?\hfill ?\quad p\hfill p\hfill  ?\hfill ?\hfill ?\hfill --\hfill ?\hfill ?\hfill ?}\hfill}}}}

\vskip .2mm
{\normalsize
\textbf{
\hspace{-5mm}
\scalebox{1}[1.0]{\makebox[5.6cm][s]{%
DOI:~\hfill~\hfill1\hfill0\hfill.\hfill2\hfill6\hfill5\hfill9\hfill9\hfill/\hfill T\hfill S\hfill T\hfill.\hfill2\hfill0\hfill 2\hfill 3\hfill.\hfill9\hfill0\hfill1\hfill0\hfill 1\hfill 5\hfill 0}}}}

\vskip .2mm\noindent
{\normalsize\textbf{\scalebox{1}[1.0]{\makebox[5.6cm][s]{%
\color{black}{V\hfill o\hfill l\hfill u\hfill m\hfill%
e\hspace{0.356em}xx,\hspace{0.356em}N\hfill u\hfill%
m\hfill b\hfill e\hfill r\hspace{0.356em}x,\hspace{0.356em}%
x\hfill x\hfill x\hfill x\hfill x\hfill%
x\hfill x\hfill \hspace{0.356em}2\hfill0\hfill x\hfill x}}}}}\\

\begin{strip}
{\center
{\LARGE\textbf{
 Design of a Maritime Autoencoder Communication System Based on Attention Mechanisms and DenseBlock}}
\vskip 9mm}

{\center {\sf \large
Xiaoling Han, Bin Lin*, Shuai Shao, Nan Wu, Haocheng Wang, Liping Qian, Yuan Wu
}
\vskip 5mm}

\centering{
\begin{tabular}{p{160mm}}

{\normalsize
\linespread{1.6667} %
\noindent
\bf{Abstract:} {\sf
As the maritime industry continues to thrive and maritime services diversify, the demand for highly reliable maritime communication systems has become increasingly prominent. However, harsh marine conditions pose significant challenges to communication systems. In this work, we propose a maritime autoencoder (MAE) communication system based on attention mechanisms and DenseBlock (AM-Dense-MAE). AM-Dense-MAE utilizes DenseBlock and long short-term memory to extract deep features and capture spatio-temporal relationships, addressing the issue of ``long-term dependency". Furthermore, the decoder incorporates spatial attention model and convolutional block attention module to enhance the preservation of crucial information and suppress irrelevant data. We employ the Rician fading channel model to simulate maritime communication channels. A substantial volume of data is utilized for model training and parameter optimization. Simulation results demonstrate that, in comparison to the benchmarks, the proposed AM-Dense-MAE exhibits better block error rate performance under various signal-to-noise ratio conditions and showcases exceptional generalization capabilities across diverse parameter settings. 
}
}

\end{tabular}
}
\vskip 6mm

\vskip -3mm
\small\end{strip}

\thispagestyle{plain}%
\thispagestyle{empty}%
\makeatother
\pagestyle{tstheadings}

\begin{figure}[!b]
\vskip -6mm
\begin{tabular}{p{44mm}}
\toprule\\
\end{tabular}
\vskip -4.5mm
\noindent
\setlength{\tabcolsep}{1pt}

\begin{tabular}{p{1.5mm}p{79.5mm}}

$\bullet$ & Xiaoling. Han, Bin. Lin, Shuai. Shao, Nan. Wu and Haocheng. Wang are with the Information Science and Technology College, Dalian Maritime University, Dalian 116026, China (E-mail: xiaolinghan@dlmu.edu.cn; binlin@dlmu.edu.cn; shao\_shuai@dlmu.edu.cn; wunan@dlmu.edu.com; buttonwxc@sina.com).\\
$\bullet$&Liping Qian is with the College of Information Engineering, Zhejiang University of Technology, Hangzhou 310014, China. (E-mail: lpqian@zjut.edu.cn).\\
$\bullet$& Yuan Wu is with the State Key Laboratory of Internet of Things for Smart City, University of Macau, Macau, China. (E-mail: yuanwu@um.edu.mo).\\

$\bullet$& Part of this work was presented at the IEEE/CIC International Conference on Communications in China 2023 \cite{SSICCC}. 
 \\
$\sf{*}$&
To whom correspondence should be addressed. \\
          &          Manuscript received: year-month-day;
          accepted: year-month-day

\\

$\bullet$& This manuscript has been accepted by Tsinghua Science and Technology, DOI: 10.26599/TST.2023.9010150.

\end{tabular}
\end{figure}\large

\large

\vspace{3.5mm}

\section{Introduction}

With the flourishing development of the maritime economy, maritime communication has become increasingly prevalent and of immense value \cite{maritime1, maritime2, maritime3}. Maritime communication plays a significant role in various fields such as water quality monitoring, marine mapping, maritime transportation and marine tourism \cite{maritime4}. Although globally covered maritime communication systems such as maritime radio communication, maritime satellite communication systems and shore-based mobile communication systems can meet the majority of maritime communication needs, existing systems still exhibit limitations in terms of quality and transmission rates for maritime services like search and rescue at sea and vessel traffic management \cite{maritime5}. Given the extreme and harsh characteristics of the marine environment, in-depth research into maritime communication reliability becomes particularly crucial. Therefore, the development of more reliable maritime communication systems emerges as a strategically important and practically significant task.

Deep learning (DL), as a critical branch of artificial intelligence (AI) technology \cite{DL1}, plays a crucial role in the design of communication physical layers. DL has applied to various modules of communication systems, including modulation \cite{DL2}, signal estimation \cite{DL3}, signal detection \cite{DL4} and channel decoding \cite{DL5}. Compared to optimizing individual modules, end-to-end communication systems based on autoencoders can achieve the best overall system performance through holistic optimization. Numerous studies have demonstrated that end-to-end communication systems exhibit excellent reliability and stability. Zhu \textit{et al.} proposed an approach employing convolutional neural networks (CNNs) to implement autoencoders \cite{AE1}. While this network exhibited certain gains at low signal-to-noise ratios (SNRs), it showed diminishing returns at high SNRs, indicating the need to enhance its generalization capability. To improve the system's generalization capability, Wu \textit{et al.} proposed a CNN-based autoencoder communication system (CNN-AE) \cite{AE2}. Compared to the reference \cite{AE1}, CNN-AE jointly optimized all modules and transmited more bits of information, thereby enhancing the network's generalization capability. Lin \textit{et al.} applied CNN-AE to an intelligent maritime communication system \cite{AE4} and proposed a CNN-based autoencoder with channel feedback (CNN-AE-CF) \cite{AE3}. The feedback signals were decoded employing the feedback decoder and then subjected to secondary encoding, thereby enhancing the system's reliability and robustness.

It is worth noting that DenseNet, a neural network densely connected technique, has significantly improved model expressiveness through skip connections and feature reuse while capturing intra-layer feature relationships. It has shown remarkable effects when combined with neural network structures such as long short-term memory (LSTM) and CNN \cite{denseLSTM, denseCNN}. The core component of DenseNet, the DenseBlock, also possesses the aforementioned network characteristics, effectively addressing the issues of gradient vanishing and information bottleneck. In recent years, numerous researchers have made improvements to the DenseBlock to enhance model performance and adapt to diverse application scenarios. For instance, in the research by Shi \textit{et al.} \cite{denseam}, they introduced the AM-DenseNet framework, which integrates attention mechanisms (AM) and enhances the DenseBlock. This framework incorporated bottleneck to address computational intensity and excessive interference from irrelevant information while extracting more critical information. In another study, the authors of \cite{denseblock1} proposed an improved pedestrian detection method based on a two-level detector feature pyramid network. This method, which incorporates DenseBlock and AM, allowed for rapid and accurate pedestrian detection across various scales and occlusion scenarios. Additionally, the authors of \cite{denseblock2} introduced a motion estimation method based on nonlinear transformation within DenseBlock. Through dense full search and cross-resolution matching sub-arrays, they achieved smoother and more robust motion estimation while providing an efficient implementation. Furthermore, Zeng \textit{et al.} introduced an improved DenseBlock in their Capsule Network \cite{denseblock3}, enhancing both time efficiency and classification accuracy, surpassing traditional capsule models on multiple datasets. The compact structure and efficient gradient propagation mechanism inherent to DenseBlock confer significant representational power upon neural networks. Consequently, the integration of DenseBlock holds promise for enhancing the fault tolerance of maritime communication systems.

Meanwhile, AM, as a crucial component of neural networks, have shown the potential to significantly enhance network expressiveness and performance. For instance, Xu \textit{et al.} introduced a hybrid model in their work \cite{CBAM1}, which combines CNN-BiLSTM with the Convolutional Block Attention Module (CBAM) technology. They successfully utilized strain and acceleration signals to identify bottom cable events. In addition, Akladar \textit{et al.} proposed a deep model based on Variational Autoencoders and CBAM in their study \cite{CBAM2}. This model infered cognitive states from terrain videos, where CBAM effectively extracts spatial channel-level attention features from local features, CNN-BLSTM learns these attention-based spatial features for cognitive state classification. Furthermore, Zeng \textit{et al.} introduced a CBAM-CNN-LSTM hybrid deep learning model in their research \cite{CBAM3}, designed for quantitative analysis in a portable spectrometer's laser-induced breakdown spectroscopy system. In this context, CBAM efficiently extracted peak features of corresponding elements while suppressing irrelevant features. These research findings underscore that CBAM, as an attention module, can significantly improve network expressiveness and performance. Therefore, the integration of AM holds promise for reducing noise interference in maritime communication systems, lowering data transmission error rates and enhancing signal transmission stability.

Based on the above analysis, to maintain highly reliable and stable communication connections in harsh maritime environments, we design a high reliability maritime autoencoder (MAE) communication system, named AM-Dense-MAE. This system integrates DL technologies such as DenseBlock, CNN and LSTM, along with AM, aiming to reduce data transmission errors, enhance the reliability of maritime communication and adapt to the changing marine environment. The primary contributions of this paper are as follows.

\begin{enumerate}
 \item We design the AM-Dense-MAE system to achieve high reliability data transmission in maritime environments. Specifically, we utilize DenseBlock to extract deep-level features, thereby enhancing the system's generalization capabilities. Simultaneously, we employ LSTM to capture spatial and temporal correlations, addressing the issue of ``long-term dependency". Furthermore, we introduce the spatial attention module (SAM) and CBAM to suppress irrelevant information, resist interference from maritime channels and extract crucial information, thereby improving transmission performance.
	\item To obtain the optimal parameters for the system, we design training and testing algorithms for AM-Dense-MAE. In particular, we conduct experiments under the Rician fading channel, employ batch data loading for training model and optimize parameters by minimizing the loss function. Once training is complete, the parameters of AM-Dense-MAE are preserved.
	\item To verify the block error rate (BLER) performance of the system and its adaptability to the environment, we conduct an extensive series of simulation experiments to test AM-Dense-MAE. The experimental results demonstrate that, compared to the benchmarks, AM-Dense-MAE exhibits improved BLER performance in simulated maritime channels, demonstrating generalization capabilities and communication reliability.
\end{enumerate}

The remaining part of this paper is organized as follows. Section II provides a detailed introduction to the establishment of maritime channels and the design specifics of AM-Dense-MAE. Then, the training and testing algorithms of AM-Dense-MAE are presented in section III. After that, section IV showcases the performance of AM-Dense-MAE under different parameter settings. Finally, conclusions are drawn in section V.

	\section{System model}

\begin{figure}[htbp]
		\centering
		\includegraphics[width=0.5\textwidth]{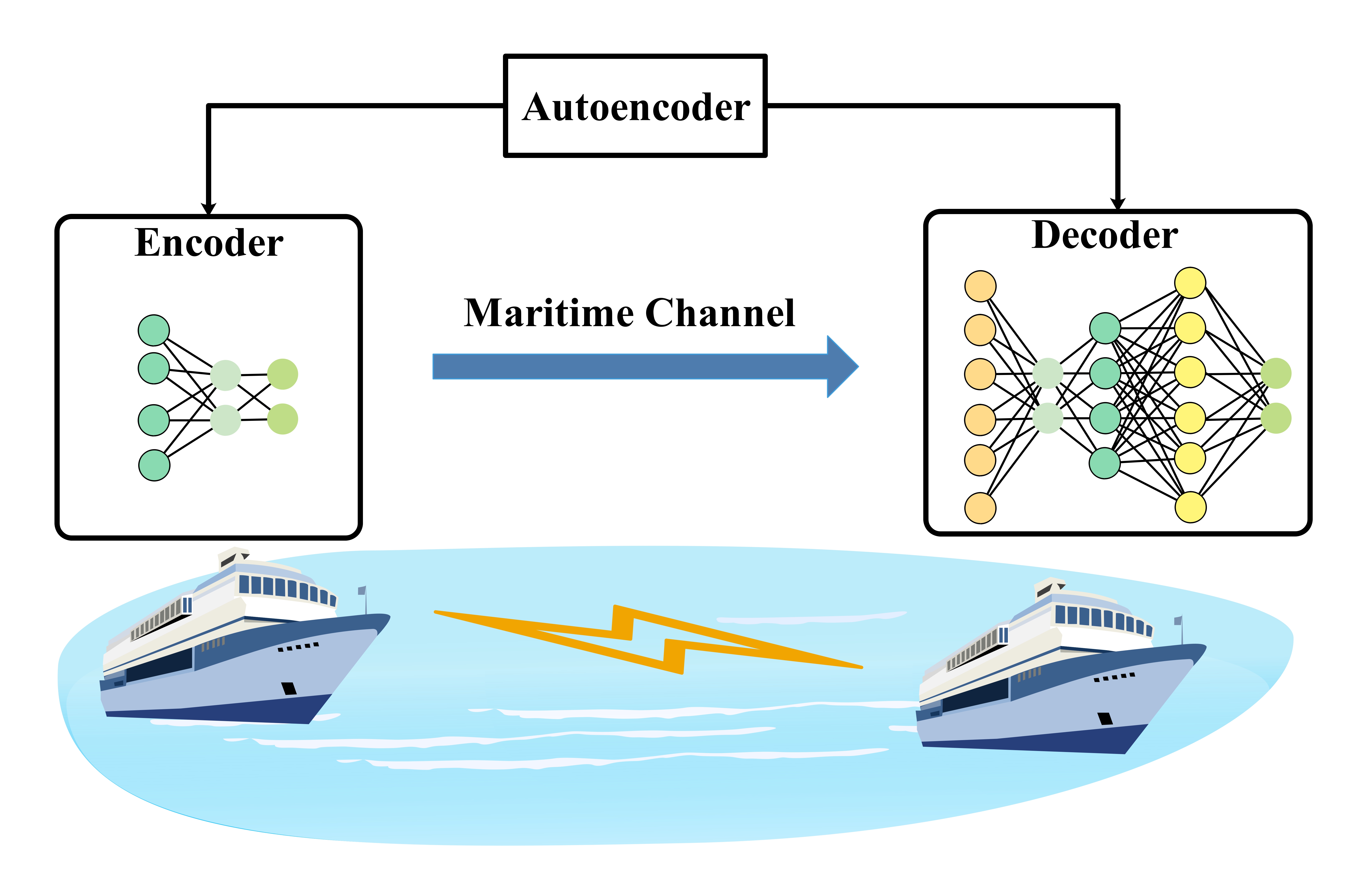}
		\caption{\textbf{System model of the MAE communication system.}}
		\label{communicationsystem}
	\end{figure}

In this section, the maritime communication system model is depicted in Figure \ref{communicationsystem}. We introduce the maritime channel model as the foundation of our design. Subsequently, we propose AM-Dense-MAE, which primarily consists of an encoder and a decoder, both composed of neural networks. Details will be elaborated in subsection 2.2.

\subsection{Maritime Channel Model}

We adopt the Rician fading channel to describe maritime channels, which primarily consist of the direct path, reflection path and scattering path. The probability density function of the Rician distribution can be expressed as
\begin{equation}
{f_p}(\bm{r})=\frac{\bm{r}}{{{\delta^2}}}{e^{-\frac{{{\bm{r}^2}+{c^2}}}{{2{\delta^2}}}}} \textit{I}(\frac{{\bm{r}c}}{{{\delta^2}}})
\end{equation}
where $\bm{r}$ represents the transmitted signal, $\delta^2$ denotes the power of the reflection and scattering components, $c^2$ represents the power of the direct component and $I(\cdot)$ represents the first-order modified Bessel function. The Rician $K$ factor is a significant parameter of the Rician fading channel model, signifying the ratio of the power of the direct signal to that of the reflected signal. The Rician $K$ factor can be expressed as
\begin{equation}
K=\frac{{{c^2}}}{{2{\delta^2}}}
\end{equation}
Thus, the probability density function of the Rician distribution can be rewritten as
\begin{equation}
{f_p}(\bm{r})=\frac{\bm{r}}{{{\delta^2}}}{e^{-(\frac{{{\bm{r}^2}}}{{2{\delta^2}}}+\textit{K})}}\textit{I}(\frac{{\bm{r}\sqrt{2\textit{K}}}}{\delta})
\label{rician}
\end{equation}

In the transmission of signals through maritime channels, the signal is not only affected by the Rician fading channel but also by additive white Gaussian noise (AWGN), which interferes with the transmission and reception of signals. The signal transmitted through the channel can be represented as
\begin{equation}
\bm{y} = \bm{r} \mathbf{h} + \mathbf{m}
\end{equation}
where $\bm{r}$ represents the signal emitted by the transmitter, $\bm{y}$ represents the signal received by the receiver and $\mathbf{m}$ represents the noise signal. $\mathbf{h}$ represents the channel fading coefficient, which varies according to equation \ref{rician}.

	\begin{figure*}[t]
		\centering
		\includegraphics[width=1\textwidth]{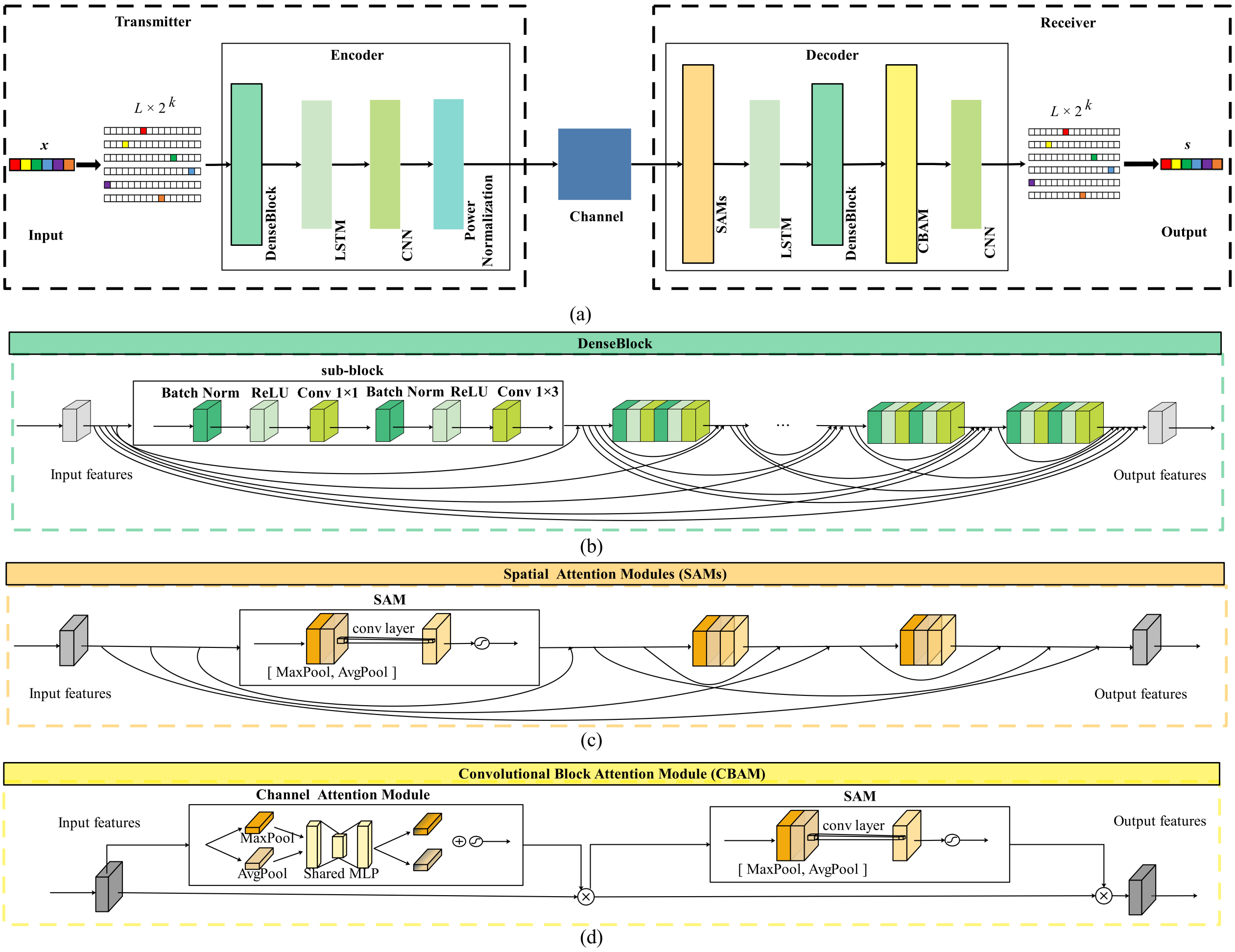}
		\caption{\textbf{System model of the proposed AM-Dense-MAE. (a) is the structure of AM-Dense-MAE. (b) is the structure of the DenseBlock. (c) is the connection structure of the SAMs. (d) is the structure of the CBAM.}}
		\label{AMMAE}
	\end{figure*}
 
 \begin{table*}[t]
		\centering
		\caption{\textbf{The structure of the proposed AM-Dense-MAE.}}
		\label{AMMAETab}
		\begin{tabular}{ccccc}
  \\
			\toprule
			\textbf{Layer position} & \textbf{Layer name} & \textbf{Layer type}&\textbf{Activation function} & \textbf{Output dimensions} \\
			\midrule
			\multirow{5}{*}{Encoder} & Input & One-hot vector & None & $(B, L, 2^k)$\\
			& DenseBlock & Conv1D   & ReLU&$(B, L, 112+2^k)$ \\
             & LSTM & LSTM& Tanh&$(B, L, 32)$ \\
             & CNN & Conv1D  & Linear&$(B, L, 2n)$ \\
             & Power Norm & none & None&$(B, L, 2n)$ \\ 

			\midrule
			\multirow{6}{*}{Decoder}& SAM & Conv1D & Sigmoid & $(B, L,32 n)$\\
             & LSTM & LSTM& Tanh&$(B, L, 32) $\\
             & DenseBlock & Conv1D  & ReLU&$(B, L, 144)$ \\
             & CBAM & Conv1D, Conv2D & Sigmoid&$(B, L, 144)$ \\
             & CNN & Conv1D & Softmax&$(B, L, 2^k)$ \\
             & Output & Non-trainable& None&$(B, L, 2^k)$ \\ 
			\bottomrule

		\end{tabular}
	\end{table*}
 
 \begin{table}[b!]
		\centering
		\caption{\textbf{The structure of DenseBlock.}}
		\label{AMMAETab1}
		\begin{tabular}{c c p{1.5cm}}
  \\
			\toprule
			 \textbf{Layer name} & \textbf{Layer type}&\textbf{Activation function} \\
			\midrule
			  BottleNeck 1 & Conv1D,  BN& ReLU\\ 
			  Concat 1 & Concat [Input, BottleNeck 1] & None \\ 
     
			  BottleNeck 2 & Conv1D,  BN & ReLU\\ 
			  Concat 2 & Concat [Concat 1, BottleNeck 2] & None \\      
			  $\cdot$$\cdot$$\cdot$ & $\cdot$$\cdot$$\cdot$ &  $\cdot$$\cdot$$\cdot$ \\ 
			  BottleNeck 8 & Conv1D, BN & ReLU\\ 
			  Concat 8 & Concat [Concat 7, BottleNeck 8] & None \\ 
     \bottomrule
		\end{tabular}
	\end{table}

\subsection{The proposed AM-Dense-MAE}

In order to achieve high reliability information transmission in the maritime environment, we design a maritime communication system named AM-Dense-MAE, as depicted in Figure \ref{AMMAE} (a) and Table \ref{AMMAETab}. The central objective of AM-Dense-MAE is to minimize data loss during transmission, ensuring highly reliable data transmission. AM-Dense-MAE comprises a transmitter and a receiver, each equipped with an encoder and a decoder. The input signal $\bm{x}$ undergoes mapping, forming a one-hot vector with dimensions $B \times L \times 2^k$, where $B$ represents batch size, $L$ denotes block length, and $k$ represents the number of bits per symbol. The input signal is encoded by the encoder, transmitted through the maritime channel with $n$ denoting the number of channel time slots. The transmitted signal is then decoded by the decoder, ultimately restoring it to the signal $\bm{s}$. In the following subsections, we will delve into the structures of the encoder and the decoder.

\subsubsection{\textbf{Encoder Structure}}

The encoder plays a crucial role in AM-Dense-MAE, responsible for encoding the signal to generate a transmittable one. The encoder consists of several components, including DenseBlock, LSTM, CNN and energy normalization layers. Each of these components possesses unique characteristics and functions, working collaboratively to achieve an efficient encoding.

To accurately capture the signal features of maritime textual information, we embed DenseBlock in AM-Dense-MAE to achieve functionality similar to DenseNet. DenseBlock, as shown in Figure \ref{AMMAE} (b) and Table \ref{AMMAETab1}, comprises 8 sub-blocks, where the output of each sub-block is not only connected to the previous one but also directly connected to all previous blocks, forming dense connections. Each sub-block in DenseBlock can directly access information from all preceding sub-blocks, facilitating the free flow of information and enhancing feature reuse. In other words, this design allows lower-level features to be passed directly to higher layers, avoiding redundant computations and improving computational efficiency.

It is worth noting that as the network depth and parameter count increase, computational costs exhibit exponential growth. The BottleNeck is introduced to address this issue. BottleNeck reduces the dimension of the input feature map utilizing one-dimensional convolution (Conv1D) ($1\times 1$) and then restores the full channel dimension utilizing two-dimensional convolution (Conv2D) ($3\times 3$). We replace the Conv2D ($3\times 3$) with Conv1D ($1\times 3$), significantly reducing the number of parameters, lowering network complexity and better handling maritime textual information. Combined with the non-linear activation function ReLU and batch normalization (BN), the complete structure of each sub-block can be represented as ``BN + ReLU + Conv1D ($1\times 1$) + BN + ReLU + Conv1D ($1\times 3$)". This approach reduces the dimension of signal, enhancing computational efficiency and improving network representational capability. The signal after being processed by DenseBlock can be expressed as
\begin{equation}
\bm{x}^{\rm{dense}}=\textit{f}_{\rm{en}}^{\rm{\ dense}}(\bm{x}, \boldsymbol{\theta}_1, ..., \boldsymbol{\theta}_8)
\end{equation}
where $\textit{f}_{\rm{en}}^{\rm{\ dense}}(\cdot)$  represents the mapping function by which the signal is processed through DenseBlock. $\bm{x}$ denotes the input signal with dimensions of $L \times 2^k$. $\boldsymbol{\theta}_1,...,\boldsymbol{\theta}_8$ are the parameters of the 1st to the 8th sub-blocks. After data processing by DenseBlock, the data dimension expands from $(B, L, 2^k)$ to $(B, L, 112+2^k)$.

Furthermore, LSTM is introduced into AM-Dense-MAE to capture the spatio-temporal dependencies of the signal, addressing the common issues of gradient vanishing and exploding in long sequence training. The signal processed by LSTM can be represented as
\begin{equation}
\bm{x}^{\rm{lstm}}=\textit{f}_{\rm{en}}^{\rm{\ lstm}}(\bm{x}^{\rm dense}, \boldsymbol{\theta}_{\rm{lstm}})
\end{equation}
where $\textit{f}_{\rm{en}}^{\rm{\ lstm}}(\cdot)$ represents the mapping function for signal processing by LSTM and $\boldsymbol{\theta}_{\rm{lstm}}$ represents the LSTM parameters. The introduction of LSTM ensures the stability of gradients during long sequence training in AM-Dense-MAE.

Additionally, CNN is incorporated into AM-Dense-MAE to achieve local perception and feature extraction of the signal utilizing a sliding window. Conv1D can map the signal into a high-dimensional complex signal, which is crucial for the spatio-temporal encoding of the source signal. The signal processed by Conv1D can be represented as
\begin{equation}
\bm{x}^{\rm{conv}}=\textit{f}_{\rm{en}}^{\rm{\ conv}}(\bm{x}^{\rm{lstm}}, \boldsymbol{\theta}_{\rm{conv}})
\end{equation}
where $\textit{f}_{\rm{en}}^{\rm{\ conv}}(\cdot)$ represents the mapping function for signal processing by the Conv1D layer and $\boldsymbol{\theta}_{\rm{conv}}$ represents the parameters of the Conv1D layer.

To ensure the quality of the transmitted signal, we introduce an energy normalization layer to limit the energy of the transmitted signal sequence. The signal processed by the energy normalization layer can be represented as
\begin{equation}
\bm{x}^{\rm{energy}}=\textit{f}_{\rm{energy}}(\bm{x}^{\rm{conv}})=\frac{\bm{x}^{\rm{conv}}}{\sqrt{\frac{2}{T}\sum_{t=1}^{T}x_t^2}}
\end{equation}
where $\textit{f}_{\rm{energy}}(\cdot)$ is the energy normalization function, $T$ is  the total number of elements in the matrix $\bm{x}^{\rm{conv}}$ and $x_t$ represents the $t$-th value in $\bm{x}^{\rm{conv}}$.

By combining DenseBlock, LSTM and CNN, the AM-Dense-MAE encoder extracts features from the signal, generating a high-quality transmittable signal. The encoded signal by the AM-Dense-MAE encoder can be represented as
\begin{equation}
\bm{r}=\bm{x}^{\rm{energy}}=\textit{f}_{\rm{en}}(\bm{x},\boldsymbol{\alpha})
\end{equation}
where $\textit{f}_{\rm{en}}(\cdot)$ represents the encoder function of AM-Dense-MAE, $\bm{x}$ represents the input to the encoder and $\boldsymbol{\alpha}$ represents the parameters of the encoder, denoted as $[\boldsymbol{\theta}_1, ..., \boldsymbol{\theta}_8, \boldsymbol{\theta}_{\rm{lstm}}, \boldsymbol{\theta}_{\rm{conv}}]$.

In summary, from the perspective of channel encoding, the DenseBlock, LSTM and CNN in AM-Dense-MAE's encoder can linearly or nonlinearly encode the input signal $\bm{x}$ in high-dimensional space \cite{sss1}. From the perspective of DL, DenseBlock maps the input to a $(112+2^k)$-dimensional signal, LSTM further maps this signal to a 32-dimensional space and CNN maps it to a $2n$-dimensional space. This multi-layered encoding process contributes to capturing rich features of the input signal, providing a more comprehensive information foundation for subsequent processing.

\subsubsection{\textbf{Decoder Structure}}

The decoder of AM-Dense-MAE is employed to decode and reconstruct received signals for the purpose of recovering transmitted content. It includes the structure of the encoder (DenseBlock, LSTM and CNN). LSTM is utilized to restore the spatio-temporal correlations of the signal, DenseBlock is responsible for the recovery of deep data features and the enhancement of expressiveness and CNN perform signal dimension transformation. Notably, to accurately recover signal features in adverse maritime environments, we introduce AM (SAM and CBAM) within the decoder.
are
To enhance the processing capability for spatial information, as shown in Figure \ref{AMMAE} (c) and Table \ref{AMMAETab2}, SAMs are employed in the decoder of AM-Dense-MAE for in-depth analysis of the received signal $\bm{y}$ to identify critical regions and learn relationships between different spatial regions. The specific signal processing steps are as follows.

 \begin{table}[t]
	\centering
	\caption{\textbf{The structure with multiple SAM connections.}}
	\label{AMMAETab2}
	\begin{tabular}{c c p{1.3cm}}
 \\
	\toprule
		\textbf{Layer name} & \textbf{Layer type}&\textbf{Activation function} \\
		\midrule
		SAM 1 & Conv1D  & Sigmoid\\ 
		Concat 1 & Concat [Concat, SAM 1]& None \\ 
		SAM 2& Conv1D  & Sigmoid\\ 
		Concat 2 & Concat [Concat 1, SAM 2]& None\\ 
		SAM 3 & Conv1D & Sigmoid\\ 
		Concat 3 & Concat [Concat 2, SAM 3]& None\\ 
  \bottomrule
	\end{tabular}
\end{table}

	\textbf{Step 1:} Channel information of the received signal is aggregated through global max-pooling and local average-pooling operations, where the number of channels corresponds to the last dimension of the received signal $\bm{y}$. This generates max-pooling feature maps and average-pooling feature maps to capture relationships between different channels of the received signal, represented as
\begin{equation}
\bm{F}_{\rm{smax}}^{\bm{y}} = p_{\rm{max}}(\bm{y})
\end{equation}
\begin{equation}
\bm{F}_{\rm{savg}}^{\bm{y}}= p_{\rm{avg}}(\bm{y})
\end{equation}
where $p_{\rm{max}}(\cdot)$ and $p_{\rm{avg}}(\cdot)$ denote max-pooling and average-pooling functions, respectively and $\bm{y}$ represents the received signal at the receiver.

	\textbf{Step 2:} The two feature maps $\bm{F}_{\rm{smax}}^{\bm{y}}$ and $\bm{F}_{\rm{savg}}^{\bm{y}}$ are concatenated to create an effective feature descriptor that highlights critical information regions.
 
	\textbf{Step 3:} The Conv1D ($1\times 1$) is applied to process the concatenated features, generating a spatial attention feature map that accentuates or suppresses different locations within the feature map. The feature map of spatial attention can be represented as
\begin{equation}
\bm{F}_{\rm{SAM}}^{\bm{y}} = \sigma(f_{\rm{conv}}([\bm{F}_{\rm{savg}}^{\bm{y}}; \bm{F}_{\rm{smax}}^{\bm{y}}]))
\end{equation}
where $f_{\rm{conv}}(\cdot)$ represents the convolutional function to adjust the number of channels and $\sigma(\cdot)$ denotes the activation function. Each input feature point receives a weight between 0 and 1.

Based on the above analysis, the signal processed by SAM can be represented as
\begin{equation}
\bm{y}^{\rm{SAM}}=\bm{F}_{\rm{SAM}}^{\bm{y}}=\textit{f}_{\rm{de}}^{\rm{\ SAM}}(\bm{y},\boldsymbol{\gamma}_{\rm{SAM1}})
\end{equation}
where $\textit{f}_{\rm{de}}^{\rm{\ SAM}}({\cdot})$ denotes the mapping function after processing with SAM and $\boldsymbol{\gamma}_{\rm{SAM1}}$ represents the parameters of SAM.

Next, the signals $\bm{y}^{\rm{SAM}}$ are sequentially processed through LSTM and DenseBlock decoding. The signals after LSTM and DenseBlock decoding can be represented as follows
\begin{equation}
\bm{y}^{\rm{lstm}}=\textit{f}_{\rm{de}}^{\rm{\ lstm}}(\bm{y}^{\rm{SAM}}, \boldsymbol{\gamma}_{\rm{lstm}})
\end{equation}
\begin{equation}
\bm{y}^{\rm{dense}}=\textit{f}_{\rm{de}}^{\rm{\ dense}}(\bm{y}^{\rm{lstm}}, \boldsymbol{\gamma}_1, ...,  \boldsymbol{\gamma}_8)
\end{equation}
where $\textit{f}_{\rm{de}}^{\rm{\ lstm}}(\cdot)$ and $\textit{f}_{\rm{de}}^{\rm{\ dense}}(\cdot)$ represent the mapping functions for signal decoding through LSTM and DenseBlock, respectively. $\boldsymbol{\gamma}_{\rm{lstm}}$ represents the parameters for LSTM decoding and $\boldsymbol{\gamma}_1, ..., \boldsymbol{\gamma}_8$ represent the parameters for decoding the 1st through 8th sub-blocks of DenseBlock.

Subsequently, to handle complex data and adapt to dynamic environments, CBAM is introduced in the AM-Dense-MAE decoder to highlight important channels, improve the model's understanding and leverage the relationships between channels. CBAM consists of channel attention module (CAM) and SAM, as shown in Figure \ref{AMMAE} (d). The specific signal processing steps are as follows.

\textbf{Step 1:}  CAM focuses on channel feature representations to highlight important channels, where the number of channels is the last dimension of the signal $\bm{y}^{\rm{dense}}$.
\begin{enumerate}
    \item We perform global max-pooling and global average-pooling operations on the signal $\bm{y}^{\rm{dense}}$ to obtain channel feature maps
\begin{equation}
\bm{F}_{\rm{smax}}^{\bm{y}^{\rm{dense}}} = p_{\rm{max}}(\bm{y}^{\rm{dense}})
\end{equation}
\begin{equation}
\bm{F}_{\rm{savg}}^{\bm{y}^{\rm{dense}}}= p_{\rm{avg}}(\bm{y}^{\rm{dense}})
\end{equation}
    \item  A shared fully connected layer processes these two feature maps to obtain weights for each channel. This feature map can be represented as
\begin{equation}
\bm{F}_{\rm{CAM}}^{\bm{y}^{\rm{dense}}} = \sigma(f_{\rm{MLP}}(\bm{F}_{\rm{smax}}^{\bm{y}^{\rm{dense}}}+\bm{F}_{\rm{savg}}^{\bm{y}^{\rm{dense}}}))
\end{equation}
where $f_{\rm{MLP}}(\cdot)$ represents a function of shared multi-layer perceptron and $\sigma(\cdot)$ represents an activation function.

    \item We multiply it with the input signal $\bm{y}^{\rm{dense}}$ to get the adjusted feature map
\begin{equation}
\bm{F}' = \bm{y}_{\rm{CAM}}^F\otimes \bm{y}^{\rm{dense}}
\end{equation}
\end{enumerate}

\textbf{Step 2:}The signal $\bm{F}'$ processed by CAM is further processed by SAM, which can be represented as
\begin{equation}
\bm{F}_{\rm{SAM}}^{\bm{F}'}=\textit{f}_{\rm{de}}^{\rm{\ SAM}}(\bm{F}',\boldsymbol{\gamma}_{\rm{SAM2}})
\end{equation}
where $\boldsymbol{\gamma}_{\rm{SAM2}}$ represents the parameters of SAM.

\textbf{Step 3:}By combining CAM and SAM, CBAM can simultaneously focus on channel and spatial information, capture key channels and spatial relationships and adaptively extract more meaningful feature representations according to task requirements and datasets. The feature map of CBAM can be represented as
\begin{equation}
\bm{F}_{\rm{CBAM}} = \bm{F}_{\rm{SAM}}^{F'}\otimes \bm{F}'
\end{equation}

Based on the above analysis, the signal processed by CBAM can be represented as
\begin{equation}
\bm{y}^{\rm{CBAM}}=\bm{F}_{\rm{CBAM}}=\textit{f}_{\rm{de}}^{\rm{\ CBAM}}(\bm{y}^{\rm{dense}},\boldsymbol{\gamma}_{\rm{CBAM}})
\end{equation}
where $\textit{f}_{\rm{de}}^{\rm{\ CBAM}}({\cdot})$ represents the mapping function for signal processing through CBAM and $\boldsymbol{\gamma}_{\rm{CBAM}}$ represents the parameters of CBAM.

Furthermore, the signal decoded through CNN can be represented as
\begin{equation}
\bm{y}^{\rm{conv}}=\textit{f}_{\rm{de}}^{\rm{\ conv}}(\bm{y}^{\rm{CBAM}}, \boldsymbol{\gamma}_{\rm{conv}})
\end{equation}
where $\textit{f}_{\rm{de}}^{\rm{\ conv}}(\cdot)$ represents the mapping function for signal decoding through CNN and $\boldsymbol{\gamma}_{\rm{conv}}$ are the parameters of CNN decoding.

In summary, compared to DenseNet-MAE \cite{SSICCC}, the AM-Dense-MAE decoder achieves more precise signal decoding by incorporating AM, leading to a more effective restoration of signal features. It is evident that AM-Dense-MAE facilitates a finer reconstruction of signal features, thereby enhancing the accuracy and efficiency of the decoding process. The signal $\bm{s}$ processed through the AM-Dense-MAE decoder can be represented as
\begin{equation}
\bm{s}=\bm{y}^{\rm{conv}}=\textit{f}_{\rm{de}}(\bm{y},\boldsymbol{\beta})
\end{equation}
where $\textit{f}_{\rm{de}}(\cdot)$ represents the decoder function. $\boldsymbol{\beta}$ represents the parameters of the AM-Dense-MAE decoder, denoted as $[\boldsymbol{\gamma}_{\rm{SAM1}}, \boldsymbol{\gamma}_{\rm{lstm}}, \boldsymbol{\gamma}_1, ..., \boldsymbol{\gamma}_8, \boldsymbol{\gamma}_{\rm{CBAM}}, \boldsymbol{\gamma}_{\rm{conv}}]$.

\subsubsection{\textbf{Loss Function}}

AM-Dense-MAE is designed to enhance the reliability and performance of maritime communication, with its primary objective being to minimize the communication transmission error rate. To enable AM-Dense-MAE adaptively adjust parameters based on channel conditions and find the optimal encoding and decoding schemes, we employ binary cross-entropy (BCE) as the loss function. This ensures the stability and efficiency of training the AM-Dense-MAE system. Additionally, BCE is compatible with the output layer of neural networks. Therefore, we embed BCE as the loss function into the overall architecture of AM-Dense-MAE. The mathematical representation of the loss function $l$ can be represented as
\begin{equation}
l = - \frac{1}{N}\sum\limits_{i = 1}^N {x_i \cdot \log } (y_i) + (1 - x_i) \cdot \log (1 - y_i)
\label{loss}
\end{equation}
where $N$ represents the number of training samples, $x_i$ denotes the $i$-th element of $\bm{x}$ and $y_i$ denotes the $i$-th element of $\bm{y}$. By minimizing the loss function, AM-Dense-MAE allows the network to better fit the training data, learn parameter configurations that enable more accurate signal transmission and thus achieve high-reliability data transmission in maritime scenarios.

\section{Algorithm Design}

\subsection{Training Algorithm Design}

Algorithm \ref{Training} describes the training process of AM-Dense-MAE. The algorithm takes the training dataset $\bm{x}$ and the Rician $K$ factor as inputs. After initializing the parameters $i$, the algorithm starts iterative training utilizing gradient descent until the loss function converges. In each iteration, the following steps are performed. 

In the transmitter, the signal $\bm{x}$ is encoded into $\bm{x}^{\rm{dense}}$ utilizing DenseBlock, $\bm{x}^{\rm{lstm}}$ utilizing LSTM and $\bm{x}^{\rm{conv}}$ utilizing CNN. The signal $\bm{x}^{\rm{energy}}$ is obtained by passing through an energy normalization layer. The transmitter then sends the signal $\bm{r}$ ($\bm{x}^{\rm{energy}}$) into the channel for transmission.
In the maritime channel, channel parameters $\mathbf{h}$ and noise $\mathbf{m}$ are generated based on the specific Rician $K$ factor. These parameters are then utilized to process the transmitted signal $\bm{r}$ and obtain the received signal $\bm{y}$.
In the decoder, the received signal $\bm{y}$ is decoded into $\bm{y}^{\rm{SAM}}$ utilizing SAM, $\bm{y}^{\rm{lstm}}$ utilizing LSTM, $\bm{y}^{\rm{dense}}$ utilizing DenseBlock, $\bm{y}^{\rm{CBAM}}$ utilizing CBAM and $\bm{y}^{\rm{conv}}$ utilizing CNN. The output signal $\bm{s}$ ($\bm{y}^{\rm{conv}}$) is obtained.
Then, the loss function is computed based on the input signal $\bm{x}$ and the output signal $\bm{s}$. The parameters are adjusted utilizing gradient descent.
This process is repeated until the loss function converges. Finally, the trained network parameters $\boldsymbol{\alpha}$ and $\boldsymbol{\beta}$ of AM-Dense-MAE are saved and outputted.

\begin{algorithm}[t]
\caption{\textbf{Training Algorithm for AM-Dense-MAE}}
\label{Training}
\begin{algorithmic}[1] 
\State \textbf{Input:} Training dataset $\bm{x}$, Rician $K$ factor.
\State \textbf{Output:} Network parameters $\boldsymbol{\alpha}$, $\boldsymbol{\beta}$ of AM-Dense-MAE.
\Statex 
\State Initialize $i=0$.
\While{Loss function not converged}
        \State $\bm{x}^{\rm{dense}}$ $\gets$ $\textit{f}_{\rm{en}}^{\rm{\ dense}}(\bm{x}, \boldsymbol{\theta}_1, ..., \boldsymbol{\theta}_8)$.\Comment{Encoder}
         \State $\bm{x}^{\rm{lstm}}$ $\gets$ $\textit{f}_{\rm{en}}^{\rm{\ lstm}}(\bm{x}^{\rm dense}, \boldsymbol{\theta}_{\rm{lstm}})$.
         \State $\bm{x}^{\rm{conv}}$ $\gets$  $\textit{f}_{\rm{en}}^{\rm{\ conv}}(\bm{x}^{\rm{lstm}}, \boldsymbol{\theta}_{\rm{conv}})$.
         \State $\bm{x}^{\rm{energy}}$  $\gets$   $\textit{f}_{\rm{energy}}(\bm{x}^{\rm{\ conv}})$.
         \State\qquad Transmit signal $\bm{r}$ ($\bm{x}^{\rm{energy}}$).
  \State $\mathbf{h}$, $\mathbf{m}$ $\gets$ $K$.\Comment{Channel}
    \State $\bm{y}$ $\gets$  $\bm{r} \mathbf{h} + \mathbf{m}$.
    \State Receive signal $\bm{y}$.\Comment{Decoder}
    \State $\bm{y}^{\rm{SAM}}$ $\gets$ $\textit{f}_{\rm{de}}^{\rm{\ SAM}}(\bm{y},\boldsymbol{\gamma}_{\rm{SAM1}})$.
    \State $\bm{y}^{\rm{lstm}}$ $\gets$ $\textit{f}_{\rm{de}}^{\rm{\ lstm}}(\bm{y}^{\rm{SAM}}, \boldsymbol{\gamma}_{\rm{lstm}})$.
    \State $\bm{y}^{\rm{dense}}$ $\gets$ $\textit{f}_{\rm{de}}^{\rm{\ dense}}(\bm{y}^{\rm{lstm}}, \boldsymbol{\gamma}_1, ...,  \boldsymbol{\gamma}_{8})$.
    \State $\bm{y}^{\rm{CBAM}}$ $\gets$ $\textit{f}_{\rm{de}}^{\rm{\ CBAM}}(\bm{y}^{\rm{dense}},\boldsymbol{\gamma}_{\rm{CBAM}})$.
    \State $\bm{y}^{\rm{conv}}$ $\gets$  $\textit{f}_{\rm{de}}^{\rm{\ conv}}(\bm{y}^{\rm{CBAM}}, \boldsymbol{\gamma}_{\rm{conv}})$.
    \State Calculate loss function $l$ based on input signal $\bm{x}$ 
           \Statex and output signal $\bm{s}$ ($\bm{y}^{\rm{conv}}$) utilizing (\ref{loss}).
    \State Optimize utilizing gradient descent.
    \State Update parameters $\boldsymbol{\alpha}$, $\boldsymbol{\beta}$.
  \State $i$ $\gets$  $i+1$.
\EndWhile
\State Save the trained parameters.
\end{algorithmic}
\end{algorithm}

\subsection{Testing Algorithm Design}

Algorithm \ref{Testing} describes the testing process of AM-Dense-MAE. The inputs include the testing dataset $\bm{x}'$, the network parameters $\boldsymbol{\alpha}$ and $\boldsymbol{\beta}$ of AM-Dense-MAE, the Rician $K$ factor and the range of SNR values. The output is the recovered sequence $\bm{s}'$ at different SNR values. In the testing algorithm, the following steps are performed for each SNR value. 

In the transmitter, the signal $\bm{x}'$ is encoded into $\bm{x}^{\prime\text{dense}}$ through DenseBlock, $\bm{x}^{\prime\text{lstm}}$ through LSTM and $\bm{x}^{\prime\text{conv}}$ through CNN. The signal $\bm{x}^{\prime\text{energy}}$ is then obtained through an energy normalization layer. The transmitter sends the signal $\bm{r}'$ ($\bm{x}^{\prime\text{energy}}$) into the channel for transmission. In the signal processing process in the maritime channel, which is consistent with training, the received signal $\bm{y}'$ is obtained. In the decoder, the received signal $\bm{y}'$ is decoded into $\bm{y}^{\prime\text{SAM}}$ through SAM, $\bm{y}^{\prime\text{lstm}}$ through LSTM, $\bm{y}^{\prime\text{dense}}$ through DenseBlock, $\bm{y}^{\prime\text{CBAM}}$ through CBAM and $\bm{y}^{\prime\text{conv}}$ through CNN. The output signal $\bm{s}'$ ($\bm{y}^{\prime\text{conv}}$) at different SNR values is obtained.

\begin{algorithm}[t]
\caption{\textbf{Testing Algorithm for AM-Dense-MAE}}
\label{Testing}
\begin{algorithmic}[1] 
\State {\bf Input:} Testing dataset $\bm{x}'$,
\Statex \qquad Network parameters $\boldsymbol{\alpha}$, $\boldsymbol{\beta}$ of AM-Dense-MAE,
\Statex \qquad Rician factor $K$,
\Statex \qquad Range of SNR values.
\State {\bf Output:}  Output signals $\bm{s}'$ at different SNR values.
\Statex 
\For{each SNR value}
    \State $\bm{x}^{'\rm{dense}}$ $\gets$ $\textit{f}_{\rm{en}}^{\rm{\ dense}}(\bm{x}', \boldsymbol{\theta}_1, ..., \boldsymbol{\theta}_{L})$.\Comment{Encoder}
     \State $\bm{x}^{'\rm{lstm}}$ $\gets$ $\textit{f}_{\rm{en}}^{\rm{\ lstm}}(\bm{x}^{'\rm dense}, \boldsymbol{\theta}_{\rm{lstm}})$.
      \State $\bm{x}^{'\rm{conv}}$ $\gets$  $\textit{f}_{\rm{en}}^{\rm{\ conv}}(\bm{x}^{'\rm{lstm}}, \boldsymbol{\theta}_{\rm{conv}})$.
       \State $\bm{x}^{'\rm{energy}}$  $\gets$  $\textit{f}_{\rm{energy}}(\bm{x}^{'\rm{conv}})$.
    \State Transmit signal $\bm{r}'$ ($\bm{x}^{'\rm{energy}}$).
    \State $\mathbf{h}$, $\mathbf{m}$ $\gets$ $K$.\Comment{Channel}
    \State $\bm{y}'$ $\gets$ $\bm{r}' \mathbf{h} + \mathbf{m}$.
    \State Receive signal $\bm{y}'$.\Comment{Decoder}
    \State $\bm{y}^{'\rm{SAM}}$ $\gets$ $\textit{f}_{\rm{de}}^{\rm{\ SAM}}(\bm{y}',\boldsymbol{\gamma}_{\rm{SAM1}})$.
    \State $\bm{y}^{'\rm{lstm}}$ $\gets$ $\textit{f}_{\rm{de}}^{\rm{\ lstm}}(\bm{y}^{'\rm{SAM}}, \boldsymbol{\gamma}_{\rm{lstm}})$.
    \State $\bm{y}^{'\rm{dense}}$ $\gets$ $\textit{f}_{\rm{de}}^{\rm{\ dense}}(\bm{y}^{'\rm{lstm}}, \boldsymbol{\gamma}_1, ...,  \boldsymbol{\gamma}_8)$.
    \State $\bm{y}^{'\rm{CBAM}}$ $\gets$ $\textit{f}_{\rm{de}}^{\rm{\ CBAM}}(\bm{y}^{'\rm{dense}},\boldsymbol{\gamma}_{\rm{CBAM}})$.
    \State $\bm{y}^{'\rm{conv}}$ $\gets$  $\textit{f}_{\rm{de}}^{\rm{\ conv}}(\bm{y}^{'\rm{CBAM}}, \boldsymbol{\gamma}_{\rm{conv}})$.
\EndFor
\end{algorithmic}
\end{algorithm}

    \section{Simulation Experiment}
To demonstrate the effectiveness of AM-Dense-MAE, we conduct numerous simulation experiments and select representative results for demonstration. We select comparative systems as benchmarks for performance evaluation. The first is DenseNet-MAE \cite{SSICCC}, which consists of Conv1D, DenseBlock and LSTM. The second system the CNN-AE \cite{AE4} for underwater communication, which utilizes an encoder-decoder structure composed of Conv1D.

    In order to assess the accuracy of data transmission in wireless communication, BLER is frequently employed as a fundamental metric. BLER, denoted as $p_{\text{b}}$, quantifies the ratio of erroneous data blocks to the total number of transmitted data blocks. The mathematical expression for BLER can be represented as
\begin{equation}
p_{\text{b}}=\frac{n_{\text{error}}}{n_{\text{all}}}
\end{equation}
where $n_{\text{error}}$ represents the quantity of erroneous data blocks and $n_{\text{all}}$ denotes the total number of transmitted data blocks.

    \subsection{Parameter Settings}

The training parameters of AM-Dense-MAE are presented in Table \ref{setting}. We employ the Adam optimizer for model optimization. The dataset is generated by randomly creating independent and identically distributed binary bit sequences, with an even distribution of 0s and 1s. The dataset consists of 25,600 messages, each composed of multiple symbols, with each symbol containing $k$ bits of information. 90\% of the dataset is allocated for training, while the remaining 10\% served as the validation set. The training epochs for AM-Dense-MAE are 150. The test set comprised 128,000 data samples. In the simulation experiments, the default training SNR is set to 2 dB, the block length $L$ is 100, the learning rate is 0.001, the batch size is 128 and the number of iterations is 150. Each symbol bit size $k$ is 4, the number of channel time slots $n$ is 2 and the coding rate $R$ equal $k/n$, which is 2. AWGN is utilized as the background noise and the value of the Rician $K$ factor is 1. In addition, the horizontal axis of the simulation graph represents the energy per bit to noise power spectral density ratio ($E_b/N_0$), which is commonly used to analyze the performance of digital communication systems.

\begin{table}[htbp]
		\centering
		\caption{\textbf{The training parameters of AM-Dense-MAE.}}
		\label{setting}
		\begin{tabular}{cc}
  \\
  	\toprule
			\textbf{Parameter Name}&\textbf{Setting}\\
			\midrule
			Optimizer&Adam\\
			Initial learning rate&0.001\\
			Loss function&BCE\\
			Network performance &BLER\\
			Batch size&128\\		
                Training epochs&150\\
			Training set size&23040\\
			Test set size&128000\\   	
			Validation set size&2560\\
			Training SNR&2 dB\\	
			\bottomrule
		\end{tabular}
	\end{table}

\subsection{Performance Analysis}

\subsubsection{\textbf{Rician $K$ Factor}}
\begin{figure}[t]
	\centering
	\includegraphics[width=0.49\textwidth]{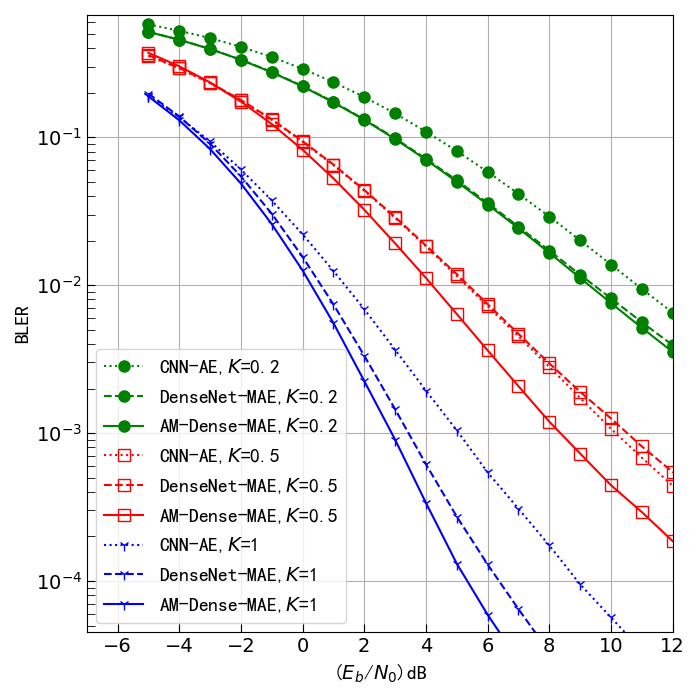}
	\caption{\textbf{Comparison of BLER performance of MAEs under different Rician $K$ factor values.}}
	\label{RicianK}
\end{figure}
We utilize different Rician $K$ factor values ($K$=0.2, 0.5, 1) to simulate Rician fading channels. As shown in Figure \ref{RicianK}, simulation results demonstrate that under Rician fading channels, the BLER performance of AM-Dense-MAE improves compared to benchmarks, CNN-AE and DenseNet-MAE.

Under identical $E_b/N_0$ conditions, the BLER values of CNN-AE, DenseNet-MAE, and AM-Dense-MAE show a decreasing trend with an increase in the Rician $K$ factor values. For instance, when $E_b/N_0$ is -2 dB and Rician $K$ factor is 0.5, the BLER value of AM-Dense-MAE is $1.7\times 10^{-1}$. With an increase in the Rician $K$ factor to 1, the BLER value of AM-Dense-MAE decreases to $4.8 \times 10^{-2}$. This is attributed to the higher Rician $K$ factor corresponding to a stronger direct signal intensity compared to reflected and scattered signals, thereby improving signal quality and reducing BLER values across all systems. Furthermore, under varying Rician $K$ factor values, AM-Dense-MAE consistently outperforms CNN-AE and DenseNet-MAE, demonstrating its superiority in adapting to complex and dynamic marine environments.

In conditions with the same Rician $K$ factor, AM-Dense-MAE showcases better BLER performance compared to CNN-AE and DenseNet-MAE. When the Rician $K$ factor is 0.2 and the BLER value is $10^{-1}$, both AM-Dense-MAE and DenseNet-MAE show an improvement of approximately 1.39 dB in BLEU performance compared to CNN-AE. When the Rician $K$ factor is 0.5 and the BLER value is $10^{-2}$, AM-Dense-MAE shows a BLEU performance improvement of approximately 1.21 dB compared to DenseNet-MAE and CNN-AE. When the Rician $K$ factor is 1 and the BLER value is $10^{-3}$, compared to CNN-AE, DenseNet-MAE's BLER performance improves by approximately 1.73 dB, while AM-Dense-MAE's BLER performance improves by approximately 2.31 dB.

The superior performance of AM-Dense-MAE and DenseNet-MAE in extracting and recovering signal features compared to CNN-AE can be attributed to the feature reuse characteristics of DenseBlock and the temporal processing capabilities of LSTM. Additionally, compared to DenseNet-MAE, AM-Dense-MAE mitigates the impact of channel conditions and noise on the receiving-end decoder by focusing on critical signal regions through AM (SAM and CBAM).

\subsubsection{\textbf{Coding Rate $R$}}

\begin{figure}[b!]
	\centering
	\includegraphics[width=0.49\textwidth]{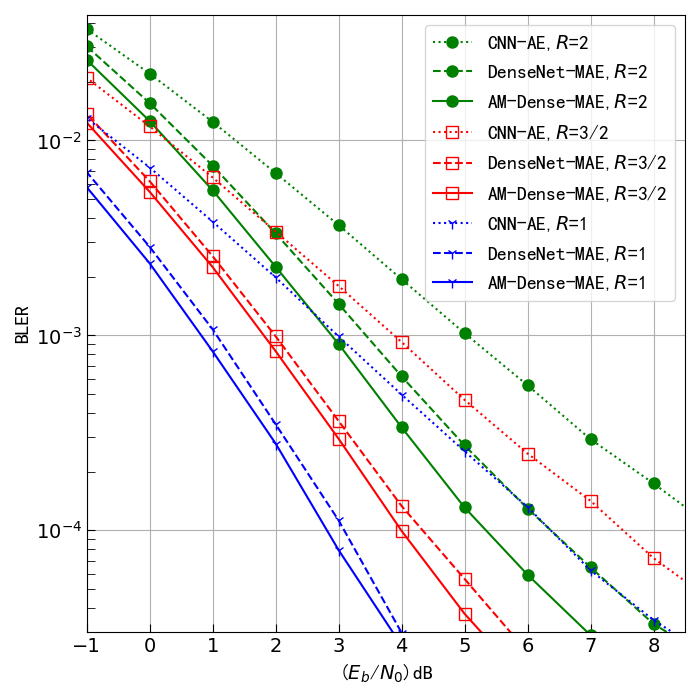}
	\caption{\textbf{Comparison of BLER performance of MAEs under different coding rates.}}
	\label{RRR}
\end{figure}
As shown in Figure \ref{RRR}, under different coding rates ($R$= 2, 3/2, 1) conditions, with the increase of $E_b/N_0$, the BLER values of CNN-AE, DenseNet-MAE and AM-Dense-MAE all exhibit a decreasing trend, indicating improved communication reliability.

At the same $E_b/N_0$ conditions, as $R$ decreases, the BLER performance of CNN-AE, DenseNet-MAE, and AM-Dense-MAE improves, demonstrating higher reliability. When $E_b/N_0$ is 2 dB, under $R$ of 2, 3/2 and 1, the BLER values of AM-Dense-MAE are $2.2\times 10^{-3}$, $8.4\times 10^{-4}$ and $2.8\times 10^{-4}$, respectively. It can be observed that with lower coding rate, the BLER performance of CNN-AE, DenseNet-MAE and AM-Dense-MAE improve, indicating higher communication reliability. This is because with larger coding rate, the transmission speed of CNN-AE, DenseNet-MAE and AM-Dense-MAE also increases, leading to a higher probability of errors. Therefore, reducing coding rate can decrease the BLER values of these communication systems, achieving higher reliability.

Compared to CNN-AE and DenseNet-MAE, AM-Dense-MAE consistently demonstrates the better BLER performance under different coding rates. When $R$ is 1 and the BLER value is $10^{-4}$, compared to CNN-AE, the BLER performance of DenseNet-MAE improves by approximately 3.3 dB, while the BLER performance of AM-Dense-MAE improves by approximately 3.6 dB. This is because AM-Dense-MAE utilizes AM to capture key information in the input sequence, thereby reducing the probability of errors. Therefore, AM-Dense-MAE can maintain lower BLER even at high coding rates, showing higher reliability.

\subsubsection{\textbf{Channel Time Slot $n$}}

\begin{figure}[t]
	\centering
	\includegraphics[width=0.49\textwidth]{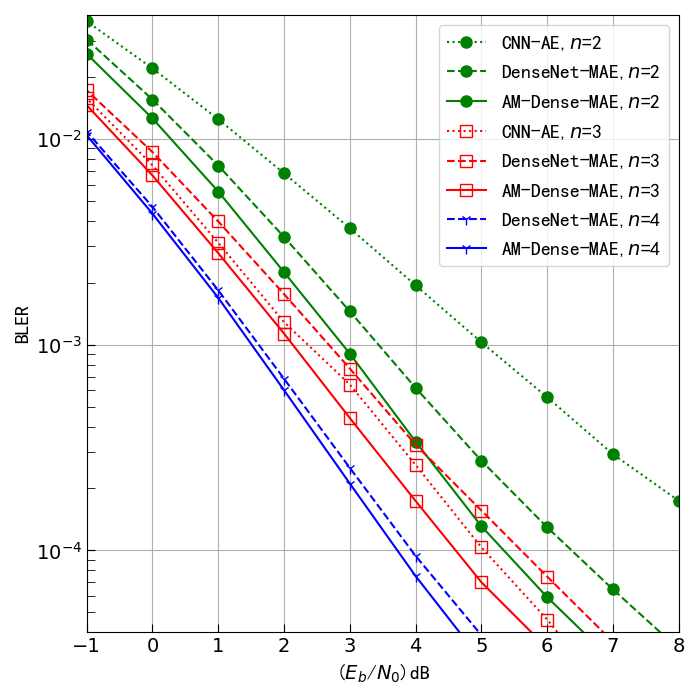}
	\caption{\textbf{Comparison of BLER performance of MAEs under different channel time slots.}}
	\label{nnn}
\end{figure}

Figure \ref{nnn} presents the BLER performance of AM-Dense-MAE, DenseNet-MAE and CNN-AE under different channel time slots ($n$= 2, 3, 4). Under the same $E_b/N_0$ conditions, as channel time slot increases, the BLER value of CNN-AE, DenseNet-MAE and AM-Dense-MAE shows a decreasing trend.

When $n$ is 2 and $E_b/N_0$ is 2 dB, the BLER values for CNN-AE, DenseNet-MAE and AM-Dense-MAE are $6.7 \times 10^{-3}$, $3.4\times 10^{-3}$ and $2.2\times 10^{-3}$, respectively. When $n$ is 3 and $E_b/N_0$ is 2 dB, the BLER values for CNN-AE, DenseNet-MAE and AM-Dense-MAE are $1.7\times 10^{-3}$, $1.3\times 10^{-3}$ and $1.1\times 10^{-3}$, respectively. It can be observed that under different channel time slot conditions, the BLER performance of AM-Dense-MAE improves compared to the benchmarks. Due to the deep network composition of DenseBlock, LSTM and CNN for extracting deep-level features of transmitted data, both DenseNet-MAE and AM-Dense-MAE perform better than CNN-AE under the same channel time slot conditions. Furthermore, AM-Dense-MAE outperforms DenseNet-MAE and the reason lies in the AM in the decoder, which allows AM-DenseNet-MAE to find critical information in more channel resources, enhancing the network's reliability.

When $n$ is 4, the BLER values of AM-Dense-MAE and DenseNet-MAE become very close. When $E_b/N_0$ is 2 dB, the BLER values for DenseNet-MAE and AM-Dense-MAE are $6.6\times 10^{-4}$, $6.0\times 10^{-4}$. It is evident that with an increase in channel time slot, the BLER values of CNN-AE, DenseNet-MAE and AM-Dense-MAE decrease, indicating higher communication reliability. This is because as channel time slot increases, the energy normalization layer of the encoder provides more channel resources, better protecting input information. On the other hand, the AM design of AM-Dense-MAE is completed at $n$=2. With an increase in channel time slot, the input data dimension at the receiving end also increases linearly, making AM-Dense-MAE more susceptible to underfitting. Therefore, dynamically adjusting the parameters allows AM-Dense-MAE to achieve maximum efficiency, providing the system with optimal reliability.
\subsubsection{\textbf{Training SNR}}

\begin{figure}[t]

\centering
\includegraphics[width=0.49\textwidth]{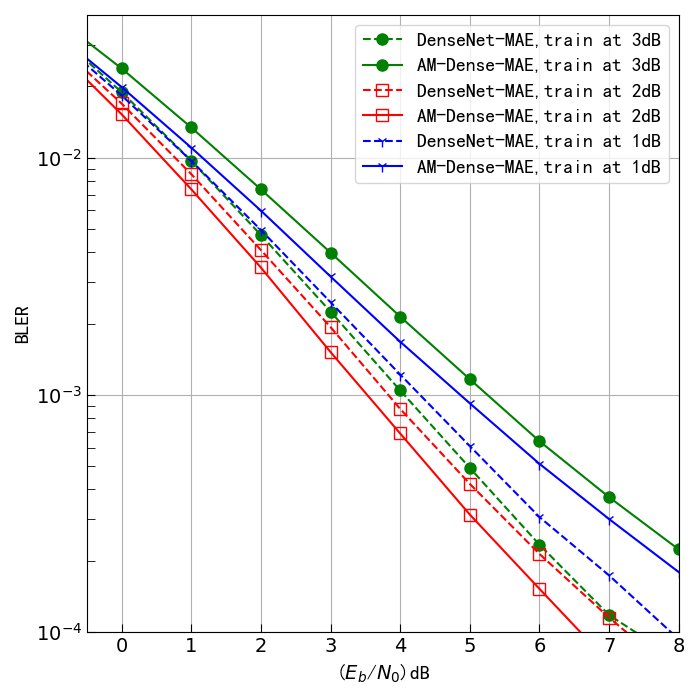}
\caption{\textbf{Comparison of BLER performance of MAEs under different training SNR conditions.}}
\label{trainSNR}
\end{figure}

Figure \ref{trainSNR} illustrates the BLER performance of DenseNet-MAE and AM-Dense-MAE under different training SNR conditions (SNR=1, 2, 3 dB). Due to the generalization capability of neural networks, DenseNet-MAE and AM-Dense-MAE can be trained at a fixed SNR and then tested over a wide range of SNR values. The receiver needs to see a sufficient number of statistical samples around the decision boundary to learn signal features corrupted by noise. Simulation results demonstrate that as $E_b/N_0$ increases, the BLER values of both models decrease. Furthermore, regardless of the $E_b/N_0$ conditions, both DenseNet-MAE and AM-Dense-MAE consistently yield lower BLER values, underscoring their superiority in communication systems.

When the training SNR is 1 dB and 3 dB, the BLER values of AM-Dense-MAE and DenseNet-MAE are both higher than the BLER values at a training SNR of 2 dB. In other words, when the training SNR is 2 dB, the BLER performance of both systems is the lowest compared to other training SNR values, achieving the highest reliability. This is because when the training SNR is too low, the noise energy is relatively high, making it challenging for the receiver to learn signal features due to excessive interference. Conversely, when the training SNR is too high, noise energy is relatively low compared to signal energy, cautilizing the receiver to only learn perfect signal representations without capturing noise characteristics, meaning any noise interference leads to misclassification by the network. It is evident that training SNR that is too low or too high is not advisable and selecting the appropriate training SNR ensures that AM-Dense-MAE has enough training samples around the decision boundary to optimize system BLER performance.

Of particular note is that, compared to DenseNet-MAE, AM-Dense-MAE does not exhibit the better BLER performance when the training SNR is 1 dB and 3 dB. Instead, its BLER performance notably improves at a training SNR of 2 dB, enhancing communication reliability. Since SAM and CBAM are designed under default parameters (SNR=2 dB), the impact of AM in AM-Dense-MAE varies across different experimental conditions. It exhibits higher adaptability to a training SNR of 2 dB. It is evident that dynamic adjustment of AM parameters and the choice of an appropriate training SNR can maximize the effectiveness of the AM within AM-Dense-MAE.

\subsubsection{\textbf{Block Length $L$}}

\begin{figure}[b!]
	\centering
	\includegraphics[width=0.49\textwidth]{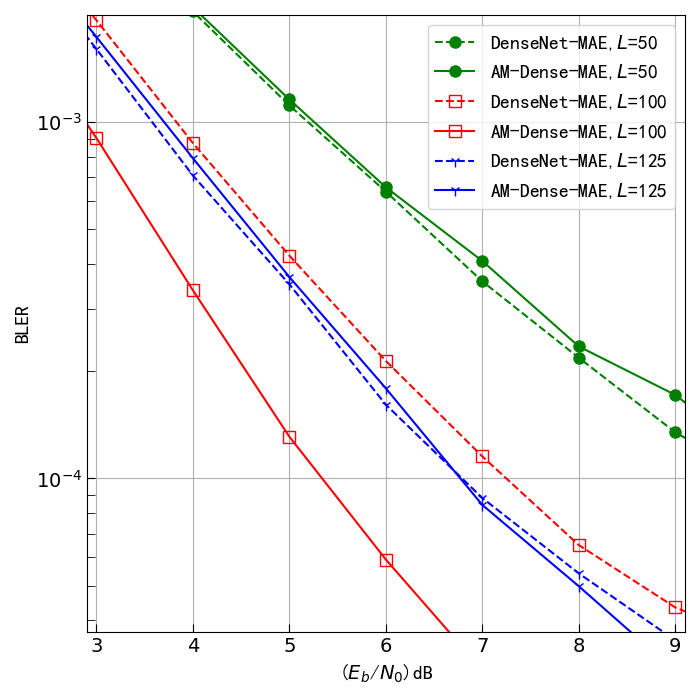}
	\caption{\textbf{Comparison of BLER performance of MAEs under different block lengths.}}
	\label{lll}
\end{figure}

As shown in Figure \ref{lll}, under different block lengths ($L$=50, 100, 125), the BLER values of CNN-AE, DenseNet-MAE and AM-Dense-MAE all decrease as the $E_b/N_0$ increases, indicating an improvement in communication reliability.

Simulation results demonstrate that when $L$ is 125, DenseNet-MAE outperforms the BLER performance of $L$ of 50 and 100. However, when $L$ is 100, the BLER performance of AM-Dense-MAE improves compared to $L$ of 50 and 125. It can be observed that excessively large or small $L$ values are not advantageous for maximizing the effectiveness of DenseNet-MAE and AM-Dense-MAE. Although $L$ of 125 allows for more redundant information in the signal, facilitating subsequent data decoding and processing, the increase in transmitted block length also increases the likelihood of errors during the overall transmission process. Conversely, while $L$ of 50 contains less information, making it more challenging for the decoder to reconstruct the data accurately, its shorter block length makes it easier to transmit without error. These two factors can be seen as a trade-off affecting the BLER of AM-Dense-MAE and DenseNet-MAE. Therefore, it is necessary to adjust the network configuration based on different communication environments for AM-Dense-MAE to effectively extract and reconstruct features. By focutilizing on the important parts of the data under limited block length, it can extract crucial information from the transmitted data, suppress noise and irrelevant information and enhance the reliability of data transmission.

\section{Conclusion}

The paper has proposed AM-Dense-MAE integrates DenseBlock, LSTM, SAM and CBAM, allowing it to extract deep-seated features and spatio-temporal relationships from transmitted signals. Through extensive data training and parameter optimization, AM-Dense-MAE has demonstrated better performance and generalizability under simulated maritime channels with Rician fading channel. Compared to the benchmarks, AM-Dense-MAE has exhibited higher reliability and lower BLER values at the same $E_b/N_0$ conditions. Notably, by fully utilizing the characteristics of DenseBlock, AM-Dense-MAE ensures efficient feature extraction and effective information transmission. Furthermore, the integration of AM further enhances the reliability and generalizability of AM-Dense-MAE. Consequently, the BLER performance of AM-Dense-MAE improves, effectively improving system reliability. Moreover, AM-Dense-MAE can withstand harsh maritime environments and meet evolving maritime service requirements. In the future, by incorporating neural network technologies such as generative adversarial networks, variational inference and deep reinforcement learning, we can further enhance the reliability, adaptability and intelligence of maritime communication systems.

\vskip 2mm
\large
\noindent
\textbf{Acknowledgment}
\vskip 2mm

\Acknow
\noindent
The work was supported by the National Key Research and Development Program of China (No. 2019YFE0111600), National Natural Science Foundation of China (No. 61971083 and No. 51939001), LiaoNing Revitalization Talents Program (No. XLYC2002078), Fundamental Research Funds for the Central Universities (No. 3132023514) and FDCT-MOST Joint Project under Grant 0066/2019/AMJ.

\renewcommand\refname{\large\textbf{References}}

\bibliographystyle{IEEEtrans}   
\bibliography{RefSS}

\begin{strip}
\end{strip}

\mbox{}
\clearpage
\clearpage
\large
\noindent

  \end{document}